\documentclass{article}

\usepackage[T1]{fontenc}
\usepackage[utf8]{inputenc}  

\usepackage[letterpaper,top=2cm,bottom=2cm,left=3cm,right=3cm,marginparwidth=1.75cm]{geometry}

\usepackage{tikz}
\usetikzlibrary{arrows.meta}
\usetikzlibrary{shapes.geometric}
\usetikzlibrary{positioning}
\usetikzlibrary{calc}
\usepackage{amsmath}
\usepackage{amssymb}
\usepackage{algorithm}
\usepackage{algpseudocode}
\usepackage{float}
\usepackage{subcaption}
\usepackage{graphicx}
\usepackage[numbers]{natbib} 
\usepackage[colorlinks=true, allcolors=blue]{hyperref}
\usepackage{amsthm}

\newtheorem{theorem}{Theorem} 
\newtheorem{lemma}{Lemma}
\newtheorem{definition}{Definition}
\newtheorem{corollary}{Corollary}

\tikzset{every picture/.style={line width=0.75pt}} 
\hypersetup{pdftitle=Cops and Robbers with Reversible Patrol: Minimum Capture Radius on Trees, pdfauthor=Wit Kowal}

\title{Cops and Robbers with Reversible Patrol:\\
Minimum Capture Radius on Trees}
\author{Wit Kowal\\
\small Faculty of Information and Communication Technology\\
\small Wrocław University of Science and Technology}
\date{}

\begin{document}

\maketitle

\begin{abstract}
    This paper studies a variant of the Cops and Robbers game in which the Cop follows
    a fixed patrol, a walk on the graph chosen before the game starts, and may reverse
    its direction before each move. He captures the Robber whenever the distance between them is at most~$\rho$, a parameter fixed before the game starts. The Robber knows the patrol and the Cop's position, but not the chosen direction. The game is a modification of the game introduced by Chiarelli, Dorbec, Stojakovi\'c and Taranenko in 2026.
    
    We focus on trees and study two parameters: $\tilde{\rho}(G)$, the minimum capture
    radius that guarantees the Cop always catches the Robber, and $\tilde{\rho}_1(G)$,
    the minimum capture radius with which the Cop wins with probability~1. After deriving upper
    and lower bounds, we obtain the exact formula for $\tilde{\rho}(G)$ and an upper bound for $\tilde{\rho}_1(G)$. Then we compare the two parameters and identify a class of trees for which $\tilde{\rho}_1(G) < \tilde{\rho}(G)$.
    Finally, we present a linear-time algorithm that computes $\tilde{\rho}(G)$ and the upper bound for $\tilde{\rho}_1(G)$.
\end{abstract}


\section{Introduction and Preliminaries}
    \subsection{Introduction}
        The game of Cops and Robbers was first introduced in 1983 by Quilliot~\cite{quilliot1983} and independently by Nowakowski and Winkler~\cite{nowakowski1983}. It is a two-player turn-based game played on a graph, in which one player, the Cop, attempts to capture the other, the Robber. In the classical variant, the Cop first chooses a starting vertex, followed by the Robber. Afterwards, players alternate turns, with each move consisting of either remaining at the current vertex or traveling along an edge to an adjacent one. The Cop wins if he occupies the same vertex as the Robber, whereas the Robber wins if he can evade capture indefinitely. \\
        Since then, numerous variants of the game have been proposed to study different operational conditions and agent behaviors; for a comprehensive overview, we refer the reader to the book by Bonato and Nowakowski~\cite{bonato2011}. Of particular interest to this study is the \emph{Patrolling Cop vs Omniscient Robber} model from 2026~\cite{PatrollingCop}. In this setup, instead of moving freely, the Cop follows a predetermined walk referred to as a patrol. To compensate for his predictability, the capture condition is relaxed: the Cop captures the Robber whenever the distance between them is at most $\rho$, where $\rho \in \mathbb{N}$ is a fixed parameter chosen prior to the game. \\
        In this paper, we extend this variant by allowing the Cop to change the patrol's direction before each turn. Specifically, for any tree $G$, we study the \textit{patrol capture radius} $\tilde{\rho}(G)$, defined as the minimum radius $\rho$ for which there exists a strategy that guarantees capturing the Robber. Furthermore, we introduce the parameter $\tilde{\rho}_1(G)$ to denote the minimal capture radius that ensures capturing the Robber with probability $1$. A more formal and in-depth description of the rules is presented in Subsection~\ref{subsec:rules}. \\
        The remainder of this paper is structured as follows. Section~\ref{sec:rho} determines $\tilde{\rho}(G)$ for trees. Section~\ref{sec:rho1} analyzes $\tilde{\rho}_1(G)$ for the same class of graphs and gives an upper bound for it. Section~\ref{sec:comparison} identifies a~class of trees where $\tilde{\rho}_1(G) < \tilde{\rho}(G)$. Section~\ref{sec:algorithm} presents a linear-time algorithm that computes $\tilde{\rho}(G)$ and this bound. Finally, Section~\ref{sec:conc} discusses open problems.

    \subsection{Preliminaries}

    \begin{definition}
        A \textbf{triod} is a tree $T$ with three leaves, and exactly one vertex $v_o$ of degree three, that we will call the \textbf{origin}.
    \end{definition}
    \begin{definition}
        Let $G$ be a graph and $H$ be a subgraph of $G$. For $u \in V(G)$, the
    distance $d(u, H)$ is \\ the minimum distance from $u$ to a vertex of $H$.
    The \textbf{eccentricity} of $H$ in $G$, denoted $ecc_G(H)$, \\ is the maximum $d(u, H)$ for $u\in V(G)$, i.e., $ecc_G(H) = max_{u\in V(G)}min_{v \in V(H)}\{d(u, v)\}$.
    \end{definition} 
    
    Let us introduce the following conventions based on \cite{PatrollingCop}:
    \begin{itemize}
        \item For a triod $T$, by $\ell_3(T)$ we denote the distance of the closest of the three leaves to the origin and call it \textbf{the triod size}.
    
        \item For a graph $G$ and a vertex $v$, by $\ell_3(v)$ we denote the maximum $\ell_3(T)$ over all triods $T$ with \\the origin $v$ induced in $G$. If $deg(v) < 3$, then $\ell_3(v) = 0$.
    
        \item For a graph $G$ we define $\mathcal{L}_G = max_{v \in V(G)}\ell_3(v)$ and $S_G = \{v \in V(G): \ell_3(v) = \mathcal{L}_G\}$.
    \end{itemize}
    
    \begin{lemma}[{\cite[Lemma 3.1]{StrongVertexSpan}}]
    \label{lem:1path}
        Let $T$ be a tree. All vertices of $S_T$ lie on the same path.
    \end{lemma}

    \begin{definition}
        Let $T$ be a tree that is not a path. In this paper, a \textbf{branch}
        of $T$ is a path from a leaf of~$T$ to the nearest vertex of degree
        greater than $2$.
    \end{definition}

    \medskip
    In the rest of the paper, we use the following conventions:
    \begin{itemize}
        \item $C$ -- the vertex occupied by the Cop,
        \item $R$ -- the vertex occupied by the Robber.
    \end{itemize}
    
    \subsection{Rules}
    \label{subsec:rules}
        We now formally define the game model, its rules, and the key parameters studied in this paper. \\
        The model closely resembles the one defined in \cite{PatrollingCop}, with the primary modification that the Cop may reverse traversal direction prior to each move.
        The game is played on a connected graph $G$, there is only one Cop and one Robber. Let $\rho \in \mathbb{N}$, we call this parameter \textit{capture radius}. The Cop is assigned an initial walk, called a \textit{patrol}, and receives no information regarding the Robber's position at any time. However, unlike in \cite{PatrollingCop}, the Cop may reverse the direction of traversal before each move, provided he is not located at the initial position of the walk. The Robber has full knowledge of the Cop's current position and the underlying patrol, but remains unaware of the Cop's chosen direction at each turn. Initially, the Cop starts at the first vertex of the patrol, then the Robber chooses his starting position.  The game then proceeds in alternating turns. On his turn, the Robber either remains at his current vertex or moves to an adjacent one. On the Cop's turn, the Cop selects a direction along the patrol and moves to the corresponding adjacent vertex, or chooses to stay in place. The Cop wins if the~distance between the Cop and the Robber satisfies $d(C, R) \leq \rho$ at any point in the game. Otherwise, if the~Robber evades capture indefinitely, the Robber wins.\\
        We refer to the game studied in~\cite{PatrollingCop} as the \textbf{Game}, and to the variant in which the Cop may reverse the patrol direction as the \textbf{GameR}. Unless stated otherwise, the rest of the paper concerns \textbf{GameR}.

    \begin{theorem}[{\cite[Theorem 3.3]{PatrollingCop}}]
    \label{the:patroll}
        In \textbf{Game} the patrol capture radius of every tree $G$ equals
            \[
                \left\lfloor \frac{\mathcal{L}_G}{2} \right \rfloor.
            \]
    \end{theorem}
    
\newpage
\section{The Cop surely catches the Robber}
\label{sec:rho}
    In this section, we establish the minimum capture radius $\tilde{\rho}(G)$ on an arbitrary tree $G$ for which there exists a strategy that strictly guarantees a win for the Cop. \\

    \begin{lemma}
    \label{lem:rho_ub}
        If $G$ is a tree, then $\tilde{\rho}(G) \leq \left\lfloor \frac{\mathcal{L}_G}{2} \right\rfloor$.
    \end{lemma}
    \begin{proof}
        This follows directly from Theorem~\ref{the:patroll}, since the Cop can simply choose to never change the~direction of the patrol.
    \end{proof}

    \begin{lemma}
    \label{lem:rho_lb}
        If $G$ is a tree, then $\tilde{\rho}(G) \geq \left\lfloor \frac{\mathcal{L}_G}{2} \right\rfloor$.
    \end{lemma}
    \begin{proof}
        If $\left\lfloor \frac{\mathcal{L}_G}{2} \right\rfloor = 0$, the claim holds, since $\tilde{\rho}(G) \in \mathbb{N}$. Assume $\left\lfloor \frac{\mathcal{L}_G}{2} \right\rfloor > 0$. \\
        To prove this, we introduce a strategy for the Robber with $\rho = \left\lfloor \frac{\mathcal{L}_G}{2} \right\rfloor - 1 $ that does not guarantee a~win, but makes it a possible outcome. \\
        Let $G$ be an arbitrary tree, and let $T$ be an induced triod in $G$ with origin $v_o$ such that $\ell_3(T) = \mathcal{L}_G$. For each branch of $T$, let $h_1, h_2, h_3$ be the vertices at distance $\rho$ from their respective leaves.  We will call them \textit{houses}. Note that the distance from any of the houses to $v_o$ is greater or equal to $\rho + 2$. Each house must be on the Cop’s patrol. Otherwise, the Robber can hide safely in the leaf of the corresponding branch. \\ Let us now construct the Robber's strategy. If the Cop's starting position is not at any of the houses, the Robber selects a branch containing a house that the Cop cannot reach without first passing through another house. The Robber then positions himself on this branch, closer to the leaf of $T$ than the Cop, and as close to the Cop as possible subject to $d(C, R) \ge \rho + 2$. Such a position exists unless the Cop is at distance $1$ from the house of this branch; in that case, the Robber positions himself at the leaf of $T$ in this branch, which is at distance $\rho + 1$ from the Cop. If the Cop starts at a house, the Robber starts at the origin of the triod. \\
        We now define the Robber's movement strategy. In each move, the Robber stays on his chosen branch, closer to the leaf than the Cop, and as close to the Cop as possible subject to $d(C, R) \ge \rho + 2$; if the Cop is at distance $1$ from the house of Robber's branch, the Robber keeps distance $\rho + 1$ instead.
        Under this condition, when the Cop reaches a house, the Robber must occupy $v_o$. At this position, the Robber waits until $d(C, R) = \rho + 1$. If the Robber can deduce which house the Cop cannot reach first (without visiting another house beforehand), he selects that branch to hide safely until the Cop reaches a house. Otherwise, the Robber chooses a branch uniformly at random. \\
        Although the probability of the Robber making the correct random choice at every step is zero, this infinite evasion sequence remains a possible outcome.
    \end{proof}

    \begin{theorem}
        If $G$ is a tree, then $\tilde{\rho}(G) = \left\lfloor \frac{\mathcal{L}_G}{2} \right\rfloor$.
    \end{theorem}
    \begin{proof}
        This is a conclusion from Lemma~\ref{lem:rho_ub} and Lemma~\ref{lem:rho_lb}.
    \end{proof}

    As a concluding remark, the ability to change direction does not improve the minimum radius compared to the patrolling variant discussed in \cite{PatrollingCop}.
    
\section{The Cop almost surely catches the Robber}
\label{sec:rho1}
    In this section, we introduce the parameter $\tilde{\rho}_1(G)$, defined as the minimum capture radius for which the Cop wins with probability 1. We then determine an upper bound of $\tilde{\rho}_1(G)$ for an arbitrary tree $G$. \\ 
    
    Let $\mathcal{T}_G$ denote the set of all induced triods $T$ in $G$ with
    $\ell_3(T) = \mathcal{L}_G$. We set
    \[
        t_G = \min_{T \in \mathcal{T}_G} ecc_G(T).
    \]
    If $G$ is a path, then $\mathcal{T}_G = \emptyset$, and we set $t_G = 0$.

    \begin{lemma}
    \label{lem:t<L}
        If $G$ is a tree, then $t_G \leq \mathcal{L}_G$.
    \end{lemma}
    \begin{proof}
        Let $G$ be an arbitrary tree. First, assume $G$ is a path, then $t_G = \mathcal{L}_G= 0$. Now, assume $G$ is not a path. \\ By Lemma~\ref{lem:1path} all vertices in $S_G$ lie on the same path. Let $P$ be the longest possible path that contains all vertices in $S_G$. We will now identify a triod $T\in \mathcal{T}_G$ such that $ecc_G(T) \leq \mathcal{L}_G$. Note that not every triod in $\mathcal{T}_G$ satisfies this condition.
        Let $v_o \in S_G$ and $P_1, P_2$ be the subpaths of $P$ that end in $v_o$, and  $P_1 \cup P_2 = P$. (Note that $|E(P_1)| \geq \mathcal{L}_G$ and $|E(P_2)| \geq \mathcal{L}_G$.) Let $P_3$ be a path starting in $v_o$ of length $ |E(P_3)|\geq \mathcal{L}_G$ such that $P_1 \cap P_3 = P_2 \cap P_3 = \{v_o\}$ (we know it exists because $v_o \in S_G$). $T$ is a triod with origin $v_o$ and branches $P_1,P_2,P_3$. \\
        Suppose there exists a vertex $u \in V(G)$ such that $d(u, T) > \mathcal{L}_G$. Let $v_1,v_2$ be the endpoints of $P$, let $v$ be the vertex of $P$ closest to $u$. We have $d(u,v) \geq d(u, T) > \mathcal{L}_G$ \\
        \textbf{Case 1.} $d(v, v_1) > \mathcal{L}_G$ and $d(v, v_2) > \mathcal{L}_G$. \\
            Let $T'$ be a triod formed by $v_1$--$v_2$ path and $u$--$v$ path. We can see that $\ell_3(T') > \mathcal{L}_G$, which is a contradiction. \\
        \textbf{Case 2.} $d(v, v_1) \leq \mathcal{L}_G$ or $d(v, v_2) \leq \mathcal{L}_G$. \\
            Suppose that $d(v, v_1) \le \mathcal{L}_G$. Then no vertex of $S_G$ other than possibly $v$ lies on the $v_1$--$v$ path. Hence, the $u$--$v$--$v_2$ path contains all vertices of $S_G$ and is longer than $P$. 
            \\ This is a contradiction.
    \end{proof}
    
    \begin{theorem}
    \label{the:rho1_ub}
        If $G$ is a tree, then $\tilde{\rho}_1(G) \leq \lfloor\frac{t_G}{2} \rfloor$.
    \end{theorem}
    \begin{proof}
        Let $G$ be an arbitrary tree. We will show the winning strategy for the Cop when $\rho = \lfloor\frac{t_G}{2} \rfloor$. \\
        First, assume that $G$ is a path with endpoints $v$ and $u$. Then the Cop catches the Robber with $\rho = 0$ by traversing $G$ from $v$ to $u$. \\ 
        Now, assume $G$ is not a path.
        Let $T\in \mathcal{T}_G$ be a triod with origin in $v_o$ such that $ecc_G(T) = t_G$. Let us name its branches $P_1,P_2,P_3$. First, let us define the Cop's patrol path as follows: \\ 
        The Cop starts at the leaf of $P_1$ and traverses the branch with the objective of reaching
        the origin $v_o$. Whenever he encounters a subtree of $G$ rooted at the Cop's current position $C$ that is not completely within his line of sight, he performs a Depth-First Search (DFS) into this subtree to clear all of its vertices. Note that during this subtree inspection, the Cop remains at a distance of at most $\rho + 1$ from the vertex on $T$ from which the detour started. Upon reaching $v_o$, he patrols $P_2$ in the same manner, and then backtracks to $v_o$ along the exact same path used to inspect $P_2$. Subsequently, he applies the~same procedure to $P_3$, and finally returns to check $P_1$, retracing the exact path of his initial patrol, repeating this entire process indefinitely. \\ 
        We now introduce the Cop's strategy.
        
        \begin{enumerate}
            \item If the Cop is at the last vertex of the current branch, he reverses the patrol's direction with probability $1/2$ (and maintains his current direction otherwise), provided he is not at the start of the patrol, in which case he cannot reverse direction and continues forward.
            \item Otherwise, he continues moving in the direction determined by his previous decision. 
        \end{enumerate}
        First, observe that when the Cop inspects a subtree via DFS, the Robber cannot slip past his position on $T$. Furthermore, if the Robber occupies this subtree when the Cop initiates the DFS, he will be captured during the search. This ensures that once the Cop finishes clearing a branch $P_i$ and returns to the origin $v_o$, the Robber cannot possibly occupy $P_i$. Also, if the Robber is located in $P_i$ when the Cop moves from $v_o$ to clear that specific branch, capture is likewise guaranteed.
        The most crucial observation relies on the information asymmetry of the game: the Robber does not know the Cop's randomized choice regarding the next patrol direction until the Cop actually makes a move from $v_o$. At this point, if the Robber is already inside that branch, it is too late for him to escape. Otherwise, the Cop continues to the end of $P_i$ and makes another independent random decision. Hence, each time the Cop leaves $v_o$, he enters the Robber's branch with probability $\frac{1}{2}$, regardless of the Robber's strategy and the history of the game. Therefore, the probability that the Robber survives the first $n$ decisions is $\left(\frac{1}{2}\right)^n \to 0$, so the Cop captures the Robber with probability $1$.
    \end{proof}

    This result demonstrates that we can possibly reduce the capture radius without compromising our probability of winning. For example, for a triod $T$, we have $\tilde{\rho}(T) = \lfloor \frac{\ell_3(T)}{2} \rfloor$ while $\tilde{\rho}_1(T) = 0$, giving a~significant improvement.

\section{Comparison of $\tilde{\rho}(G)$ and $\tilde{\rho}_1(G)$ }
\label{sec:comparison}
    Since $\tilde{\rho}_1(G) \le \lfloor \frac{t_G}{2} \rfloor$ and
    $\tilde{\rho}(G) = \lfloor \frac{\mathcal{L}_G}{2} \rfloor$, every tree with
    $\lfloor \frac{t_G}{2} \rfloor < \lfloor \frac{\mathcal{L}_G}{2} \rfloor$ satisfies
    ${\tilde{\rho}_1(G) < \tilde{\rho}(G)}$. We now study the remaining trees,
    i.e., those with $\lfloor \frac{t_G}{2} \rfloor =\lfloor \frac{\mathcal{L}_G}{2} \rfloor$;
    for them it remains open whether $\tilde{\rho}_1(G) = \tilde{\rho}(G)$.
    Note that this holds if and only if $t_G = \mathcal{L}_G$, or
    $t_G = \mathcal{L}_G - 1$ and $2 \nmid \mathcal{L}_G$.

    \begin{lemma}
    \label{lem:S>1}
        If $G$ is a tree and $|S_G| > 1$, then $t_G = \mathcal{L}_G$.
    \end{lemma}
    \begin{proof}
        Let $G$ be an arbitrary tree such that $|S_G| > 1$. If $G$ is a path, the claim holds. Assume $G$ is not a path.
        Let $v_1,v_2 \in S_G$ be distinct and let $T_1, T_2 \in \mathcal{T}_G$ be triods with origins in $v_1$ and $v_2$ respectively, such that $\ell_3(T_1)=\ell_3(T_2) = \mathcal{L}_G$. Now, if we take any $T_3 \in \mathcal{T}_G$ such that $ecc_G(T_3) = t_G$, we can see that at least one of the branches from $T_1$ or $T_2$ is not included in $T_3$. Thus, $t_G \geq \mathcal{L}_G$ and from Lemma~\ref{lem:t<L} we have $t_G \leq \mathcal{L}_G$.  
    \end{proof}

    Similarly to $\ell_3(v)$, we define $\ell_4(v)$ to be the maximum length of the shortest branch among all 4-branched starlike trees centered at $v$. If $deg(v) < 4$, then $\ell_4(v) = 0$. It is easy to see that $\ell_4(v) \leq \ell_3(v)$.
    
    \begin{lemma}
    \label{lem:l4}
        If $G$ is a tree and  $max_{v\in V(G)}\ell_4(v) = \mathcal{L}_G$, then $t_G = \mathcal{L}_G$.
    \end{lemma}
    \begin{proof}
        The argument is analogous to the proof of Lemma~\ref{lem:S>1}, one of the starlike tree branches is not included in the triod.
    \end{proof}

    \begin{lemma}
    \label{lem:existance_t_branch}
        Let $G$ be a tree that is not a path and $T\in\mathcal{T_G}$ a triod with origin $v_o$ such that $ecc_G(T) = t_G$. Then there is $u \in V(T)$ and $t \in V(G)$ such that $d(t, T) = d(t, u) = t_G$ and there exists a path $P$ of length greater or equal to $t_G$ starting at $u$ that contains no other vertices from either the $u$--$t$ path or the $u$--$v_o$ path.
    \end{lemma}
    \begin{proof}
        If $G = T$, then $t_G = 0$. Hence $P = (\{u\}, \emptyset)$. \\ 
        Suppose $G \neq T$ and there are no such $u$ and $t$. Let $U$ be the set
        of vertices $u_i \in V(T)$ for which there exists $t_i \in V(G)$ with
        $d(t_i, u_i) = d(t_i, T) = t_G$, and for each $u_i \in U$ fix one such
        vertex $t_i$. All vertices of $U$ lie in different branches of $T$;
        otherwise, if $u_i$ and $u_j$ lie on the same branch and
        $d(u_i, v_o) \le d(u_j, v_o)$, then the $u_i$--$t_j$ path passing
        through $u_j$ satisfies the conditions of the lemma. Hence $|U| \le 3$.
        Moreover, for each $u_i \in U$, every vertex $t'$ with
        $d(t', u_i) = d(t', T) = t_G$ is reached from $u_i$ through the same
        neighbour as $t_i$; otherwise, the $u_i$--$t'$ path satisfies the
        conditions of the lemma. \\
        We now identify a triod $T'$ consisting of the $t_i$--$u_i$--$v_o$ paths
        for all $u_i \in U$, together with all branches of $T$ that contain none
        of the vertices of $U$. It follows that $T' \in \mathcal{T}_G$ and
        $ecc_G(T') < t_G$. This is a~contradiction. 
    \end{proof}
    
    \begin{theorem}
    \label{the:t=L}
        Let $G$ be a tree, then $t_G = \mathcal{L}_G$ if and only if $|S_G|>1$ or ${max_{v\in V(G)}\ell_4(v) =\mathcal{L}_G}$.
    \end{theorem}
    \begin{proof}  \leavevmode\par
        \noindent($\Longleftarrow$) \\
        Obvious from Lemma~\ref{lem:S>1} and Lemma~\ref{lem:l4}. \\ 
  
        \noindent($\Longrightarrow$) \\
        Let $G$ be an arbitrary tree. If $G$ is a path, then $max_{v\in V(G)}\ell_4(v) = 0 = \mathcal{L}_G$. Assume $G$ is not a path and $t_G=\mathcal{L}_G$ and let $T\in \mathcal{T}_G$ be a triod with origin $v_o$ such that $ecc_G(T) = t_G$. \\ Let's choose $u \in V(T)$ and $t \in V(G)$ according to Lemma~\ref{lem:existance_t_branch}.
        We define a subgraph $H \subseteq G$ composed of the two branches of $T$ not containing $u$, 
        the $v_o$--$u$ path, the $u$--$t$ path, and the longest path starting at $u$ that contains no other vertices of $H$. If $u = v_o$, we simply take $H$ to be $T$ together with $u$--$t$ path. The vertices $v_o$ and $u$ are called the origins of $H$. From Lemma~\ref{lem:t<L} and Lemma~\ref{lem:existance_t_branch} all branches of $H$ are of length at least $t_G = \mathcal{L}_G$.\\
        Now there are 2 scenarios: 

        \begin{enumerate}
            \item $u=v_o$: In this case $H$ is a 4-branched starlike tree, thus ${max_{u\in V(G)}\ell_4(u) = \ell_4(v_o) =  \mathcal{L}_G}$.
            \item $u\neq v_o$: In this case we can construct a triod $T'$ by excluding from $H$ one of the branches starting in $v_o$. The origin of $T'$ is $u$ and $\ell_3(T') = \mathcal{L}_G$, so $u \in S_G$. Hence, 
            $|S_G| > 1$.
        \end{enumerate}
    \end{proof}

    Next, we consider trees satisfying $t_G = \mathcal{L}_G-1$ and $2 \nmid \mathcal{L}_G$. 
    Since $t_G \neq \mathcal{L}_G$, by Theorem~\ref{the:t=L} we have $|S_G| = 1$ and $max_{v\in V(G)}\ell_4(v) < \mathcal{L}_G$.
    By arguments similar to those in the proofs of Lemmas~\ref{lem:S>1},
    \ref{lem:l4} and Theorem~\ref{the:t=L}, now applied to branches of length
    at least $\mathcal{L}_G - 1$ and using $|S_G| = 1$ to conclude that
    $u \notin S_G$, we obtain that
    $\max_{v \in V(G)} \ell_4(v) = \mathcal{L}_G - 1$ or
    $\max_{v \in V(G) \setminus S_G} \ell_3(v) = \mathcal{L}_G - 1$,
    and conversely.

    \begin{corollary}
        Let $G$ be a tree. Then $\lfloor\frac{t_G}{2}\rfloor = \lfloor\frac{\mathcal{L}_G}{2}\rfloor$ if and only if one of the following holds:
        \begin{itemize}
            \item $|S_G| > 1$
            \item $max_{v\in V(G)}\ell_4(v) = \mathcal{L}_G$
            \item $2 \nmid \mathcal{L}_G$ and $max_{v \in V(G)} \ell_4(v) = \mathcal{L}_G - 1$
            \item $2 \nmid \mathcal{L}_G$ and $max_{v \in V(G) \setminus S_G} \ell_3(v) = \mathcal{L}_G - 1$
        \end{itemize}
    \end{corollary}
    
\begin{figure} [H]
        \centering
        \includegraphics[width=0.5\linewidth]{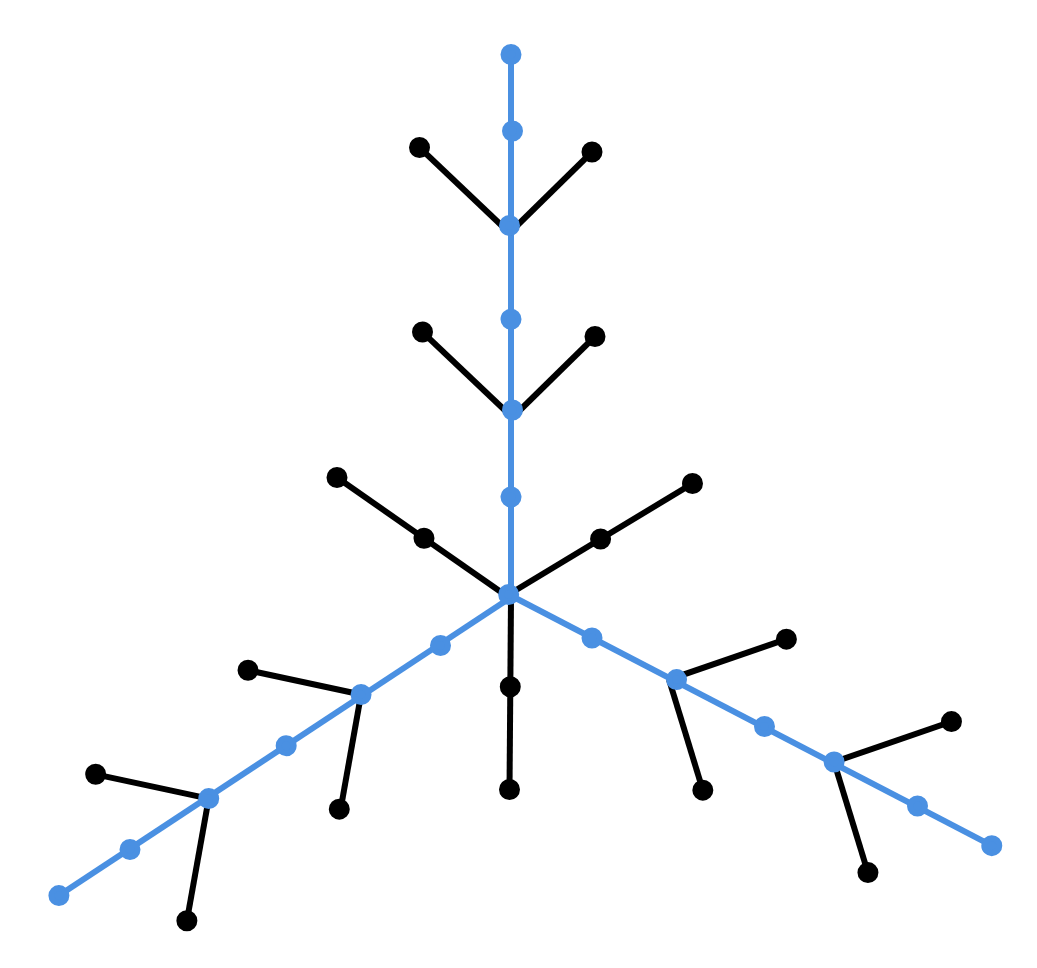}
        \caption{A tree $G$ with $\tilde{\rho}_1(G) < \tilde{\rho}(G)$.}
        \label{fig:example}
    \end{figure}

    Figure~\ref{fig:example} presents an example of a tree $G$ such that $\tilde{\rho}_1(G) < \tilde{\rho}(G)$. The triod $T$ with $ecc_G(T) = t_G$ is marked blue. For this tree, $t_G = 2$ and $\mathcal{L}_G = 6$, so $\tilde{\rho}_1(G) \leq 1$ and $\tilde{\rho}(G)=3$. 

\section{Algorithm}
\label{sec:algorithm}
    In this section, we present a linear-time algorithm that computes both $\tilde{\rho}(G)$ and $\lfloor\frac{t_G}{2}\rfloor$ for a tree $G$.
    \subsection{Core Idea}
        For a path $p$ starting at a node $v$, let $\mathrm{dir}(p)$ denote the neighbour of $v$ through which $p$ leaves $v$. Based on its current knowledge, each node $v$ maintains the following values for the three longest paths $p_1(v), p_2(v), p_3(v)$ starting at $v$ that pairwise share no vertex other than $v$:
        \begin{itemize}
            \item their lengths $\mathrm{len}(p_x(v))$ and directions $\mathrm{dir}(p_x(v))$;
            \item for each path $p_x(v)$, the maximum distance $s_x(v)$ to $p_x(v)$ from a node
                    whose path to $v$ passes through $\mathrm{dir}(p_x(v))$;
            \item the maximum distance $t(v)$ from any node to the triod formed by these paths.
        \end{itemize}
        
       Initially, the nodes have no information: all stored lengths and distances are set to $0$, and all directions are undefined. In \textbf{Phase 1}, the information is propagated bottom-up from the leaves toward the center: a node sends its information to a neighbour once it has received information from all its other neighbours. At the end of this phase, complete information is held exclusively by the~center node, while all other nodes lack data about the subtrees into which their own messages were forwarded. \\
        In \textbf{Phase 2}, information is propagated outward from the center node along the same edges, but in the opposite direction. Each node forwards information only after it holds complete information about the tree. At the end of this phase, every node holds complete information, which allows us to compute $\mathcal{L}_G = \max\{\mathrm{len}(p_3(v))\}$ and $t_G = \min\{t(v) :\mathrm{len}(p_3(v)) = \mathcal{L}_G\}$.

        \begin{figure}[H]
            \centering
            \begin{subfigure}[b]{0.48\textwidth}
                \centering
                \includegraphics[width=0.6\linewidth]{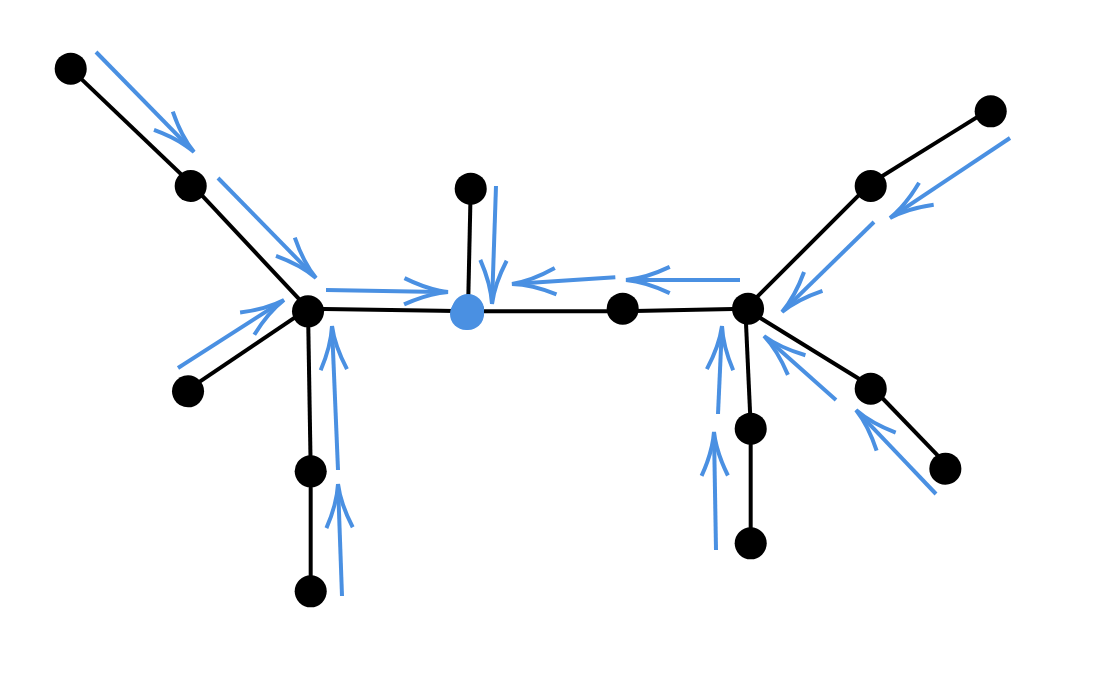}
                \caption{Phase 1}
            \end{subfigure}
            \hfill
            \begin{subfigure}[b]{0.48\textwidth}
                \centering
                \includegraphics[width=0.6\linewidth]{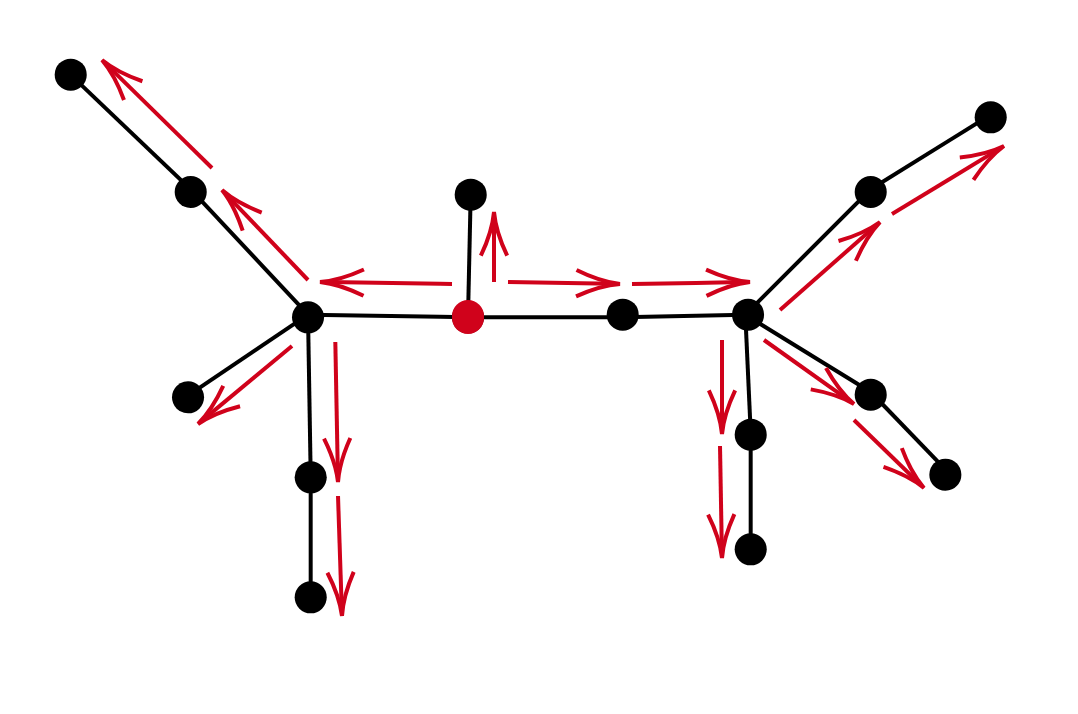}
                \caption{Phase 2}
            \end{subfigure}
            \caption{Direction of information propagation in the two phases.}
            \label{fig:phases}
        \end{figure}

    \subsection{Propagating information}

        \subsubsection{Phase 1}
            Consider the propagation of information from node $v$ to node $u$. We check whether $\mathrm{len}(p_1(v)) + 1$ exceeds any of the three path lengths currently stored at $u$. If it does, we update \\$t(u) \leftarrow \max\{t(u), s_1(v), \mathrm{len}(p_2(v)), \mathrm{len}(p_3(u))\}$ and then insert the new path, stored with \\$s_x(u) = \max\{s_1(v), \mathrm{len}(p_2(v))\}$, into the three stored paths at $u$, discarding the shortest one. Otherwise, we update $t(u) \leftarrow \max\{t(u), \mathrm{len}(p_1(v)) + 1\}$. In both cases, the directions are updated as needed.

        \begin{proof}[Correctness]
            We assume that the information held by $v$ and $u$ is correct. Since $u$ has not yet received any information from the subtree rooted at $v$, and $v$ has not received any information from $u$, all values stored at $v$ refer only to the subtree rooted at $v$. In particular, the longest path from $v$ does not contain $u$, so extending it by the edge $vu$ yields a path that shares no vertex other than $u$ with the paths stored at $u$.

            \textbf{Case 1.} If the new path is longer than one of the three stored paths, the path of length $\mathrm{len}(p_3(u))$ is removed from the triod, so its vertices are now at distance at most $\mathrm{len}(p_3(u))$ from it. The vertices of the subtree rooted at $v$ are at distance at most $s_1(v)$ from the new triod if their closest point lies on the longest path from $v$, and at most $\mathrm{len}(p_2(v))$ otherwise; the same argument shows that $s_x(u) = \max\{s_1(v), \mathrm{len}(p_2(v))\}$. The distances of all remaining vertices do not change. \\ Hence $t(u) \leftarrow \max\{t(u), s_1(v), \mathrm{len}(p_2(v)), \mathrm{len}(p_3(u))\}$.

            \textbf{Case 2.} Otherwise, the triod at $u$ does not change. Every vertex of the subtree rooted at~$v$ reaches the triod through $u$, so its distance to the triod is at most $\mathrm{len}(p_1(v)) + 1$.\\ Hence $t(u) \leftarrow \max\{t(u), \mathrm{len}(p_1(v)) + 1\}$.
        \end{proof}

            In the pseudocode, this procedure is called \textsc{PropagatePhase1$(v, u)$}.

        \subsubsection{Phase 2}
        Consider the information propagation from node $v$ to node $u$. If $\mathrm{dir}(p_1(v)) = u$, we execute the procedure from \textbf{Phase 1} using $p_2(v)$ and $p_3(v)$ in place of $p_1(v)$ and $p_2(v)$. Otherwise, if $\text{dir}(p_2(v)) = u$, we use $p_3(v)$ in place of $p_2(v)$. If neither condition holds, we perform the same operation as in \textbf{Phase 1}. 

        \begin{proof}[Correctness]
            At this point $v$ holds complete information, and $u$ holds correct information about all its directions except $v$. The longest path from $u$ through $v$ is the edge $uv$ extended by the longest path stored at $v$ whose direction is not $u$. Nodes whose path to $v$ passes through $\mathrm{dir}(p_x(v))$ are at distance at most $s_x(v)$ from this path, and all other nodes outside the subtree of $u$ reach it through $v$, so their distance is at most the length of the next longest path at $v$ not leading to $u$. The rest of the argument is the same as in Phase~1.
        \end{proof}
            In the pseudocode, this procedure is called \textsc{PropagatePhase2$(v, u)$}.

    \subsection{Time Complexity}
        Each edge carries exactly one message in each phase, and each update takes $O(1)$ time. Hence, the~algorithm runs in linear time, i.e., in $O(|V| + |E|) = O(|V|)$ time.

    \subsection{Pseudocode}
        Now we present a pseudocode for the algorithm that calculates $\tilde{\rho}(G)$ and $\lfloor\frac{t_G}{2}\rfloor$.
        Note that this can be easily modified to also return the triod $T$ such that $ecc_G(T) = t_G$.
    
        \begin{algorithm}[H]
        \caption{Optimal Capture Radius Computation}
        \label{alg:opt_rad}
        \scriptsize
        \begin{algorithmic}[1]
        \Require Tree $T = (V, E)$ represented as adjacency lists
    
        \Function{OptRad}{$T$}
            \If{$|V| = 1$}
            \State \Return $0, 0$
            \EndIf
            \State $n \gets |V|$
            \State $\text{best\_t} \gets \infty$; \quad $L \gets -1$
            \State Initialize arrays $p_1, p_2, p_3$ of size $n$ holding triples $(\text{length}, \text{dir}, s)$ with default values $\langle 0, -1, 0 \rangle$
            \State Initialize array $t$ of size $n$ with default value $0$
            \State $deg \gets$ array of node degrees in $T$
            \State $Q \gets$ empty queue
    
            \For{each $v \in V$}
                \If{$deg[v] = 1$}
                    \State $Q.\text{push}(v)$
                \EndIf
            \EndFor
    
            \Statex \Comment{\textbf{Phase 1: Bottom-up propagation (Leaves to Center)}}
            \While{\textbf{true}}
                \State $v \gets Q.\text{front}()$
                \If{$deg[v] = 0$}
                    \State \textbf{break} \Comment{Center reached}
                \EndIf
                \State $Q.\text{pop}()$
    
                \For{each $u \in T[v]$}
                    \If{$deg[u] > 0$}
                        \State \Call{PropagatePhase1}{$v, u$}
                        \State $deg[u] \gets deg[u] - 1$
                        \State $deg[v] \gets deg[v] - 1$
                        \If{$deg[u] = 1$}
                            \State $Q.\text{push}(u)$
                        \EndIf
                    \EndIf
                \EndFor
            \EndWhile
    
            \Statex \Comment{\textbf{Phase 2: Top-down propagation (Center to Leaves)}}
            \State $visited \gets$ boolean array of size $n$, initialized to \textbf{false}
    
            \While{$Q$ is not empty}
                \State $v \gets Q.\text{pop}()$
                \State $visited[v] \gets \textbf{true}$
                \If{$p_3[v].\text{length} > L$}
                    \State $L \gets p_3[v].\text{length}$; \quad $\text{best\_t} \gets t[v]$
                \ElsIf{$p_3[v].\text{length} = L$}
                    \State $\text{best\_t} \gets \min(\text{best\_t}, t[v])$
                \EndIf
    
                \For{each $u \in T[v]$}
                    \If{\textbf{not} $visited[u]$}
                        \State \Call{PropagatePhase2}{$v, u$}
                        \State $Q.\text{push}(u)$
                    \EndIf
                \EndFor
            \EndWhile
    
            \State \Return $\lfloor L/2\rfloor, \lfloor \text{best\_t} / 2 \rfloor$
        \EndFunction
    
        \end{algorithmic}
        \end{algorithm}

\section{Conclusions}
\label{sec:conc}
    Several questions remain open. We do not know whether the upper bound
    $\lfloor t_G / 2 \rfloor$ is tight, and the~exact value of
    $\tilde{\rho}_1(G)$ for trees remains unknown.
    A natural direction is to generalize the strategy from Section~\ref{sec:rho1}
    by letting the Cop patrol a subtree with more than three leaves, designing
    the patrol so that different parts of it traverse the same paths. Since the
    Robber then cannot distinguish them, the Cop's position along the patrol
    becomes less predictable, which may lead to better upper bounds.
    Moreover, the values of $\tilde{\rho}$ and $\tilde{\rho}_1$ for other
    classes of graphs are also open.

\section*{Acknowledgements}
This paper is based on the author's engineering thesis written at Wrocław University of Science and Technology. The author thanks his supervisor, dr inż.\ Małgorzata Sulkowska, for her guidance.

\section*{Use of AI tools}
    During the preparation of this paper, the author used Claude (Anthropic) and
    Gemini (Google) to improve the language, grammar and style of the text, to assist
    with \LaTeX{} typesetting and translation, to suggest textbooks as sources for
    standard definitions, and to review drafts by pointing out errors and gaps in
    proofs and suggesting the wording of corrections. The research problems, the ideas,
    the main results, the proofs, the algorithm and the conclusions are the author's
    own work; no result or proof idea was proposed by an AI tool. All AI-assisted
    content was critically reviewed and verified by the author, who takes full
    responsibility for the content of this paper.

\bibliographystyle{plainnat} 
\bibliography{refs}    

\end{document}